\documentclass{IEEEcsmag}

\usepackage[colorlinks,urlcolor=blue,linkcolor=blue,citecolor=blue]{hyperref}
\expandafter\def\expandafter\UrlBreaks\expandafter{\UrlBreaks\do\/\do\*\do\-\do\~\do\'\do\"\do\-}
\usepackage{upmath,color}

\usepackage{graphicx}

\jvol{XX}
\jnum{XX}
\paper{8}
\jmonth{Month}
\jname{Publication Name}
\jtitle{Publication Title}
\pubyear{2021}

\begin{document}

% \sptitle{Article Type: Description  (see below for more detail)}

\title{Delivering the Right to Be Forgotten under GDPR: The Promise and Limits of Machine Unlearning}

\author{Ziyao Liu}
\affil{Nanyang Technological University, Singapore}

\author{Yu Jiang}
\affil{Nanyang Technological University, Singapore}

\author{Kwok-Yan Lam}
\affil{Nanyang Technological University, Singapore}

\markboth{Delivering the Right to Be Forgotten under GDPR}{}

\begin{abstract} The RTBF under GDPR, which allows individuals to have their personal data erased, poses significant challenges for AI models, especially LLMs, which can memorize training data in their parameters. Machine unlearning offers a promising way to address these challenges. We examine its practical limits and identify priorities for data protection.
\end{abstract}

\maketitle

\chapteri{T}he General Data Protection Regulation (GDPR) establishes a comprehensive framework for protecting personal data in the European Union (EU), with requirements covering transparency, purpose limitation, data minimization, and data security. Within this framework, the right to be forgotten (RTBF) allows individuals to request that organizations erase their personal data with undue delay.
Implementing this right in AI models, particularly large language models (LLMs), is challenging because memorized information can be difficult to trace and remove. Various techniques have been investigated by the research community, including retraining from scratch, guardrails for output filtering, perturbation-based methods, e.g., noise injection for differential privacy, and machine unlearning (MU). Retraining is computationally expensive and requires access to the retained training data. Output guardrails filter generated responses, so an attacker who bypasses them may still recover personal data memorized by the model. Perturbation-based methods can reduce model utility by introducing noise during training or inference. These limitations motivate a focus on machine unlearning (MU), which offers a promising way to remove the influence of designated training data directly from the model at lower computational cost while preserving model utility, but whose algorithmic capabilities must be integrated into the broader process of fulfilling erasure requests. This article examines RTBF requirements and the state of the art in MU, assessing how existing techniques can support regulatory compliance, from identifying what must be forgotten to providing evidence of effective erasure.

\section{Introduction}

Article 17 of GDPR establishes the right to erasure, commonly known as RTBF, under specified grounds and subject to defined exceptions \cite{gdpr2016}. Giving practical effect to this right requires organizations to address how personal data are processed across their systems. When such data have been used for model training, deleting the original records does not automatically update the resulting model. This creates a gap between removing source data and addressing what a deployed system has learned from them.

Machine unlearning \cite{bourtoule2021machine} offers a promising technical response to this challenge. It seeks to remove the influence of designated training data from a trained model while avoiding the cost of retraining from scratch. An effective MU mechanism could allow organizations to respond to erasure requests while preserving the utility of their AI services. This possibility is particularly relevant to LLMs, which may memorize and reveal personal information through generated responses \cite{liu2025rethinking}, and federated learning (FL), where an individual's data can influence a shared model through distributed training \cite{liu2024survey}. However, GDPR does not prescribe a particular MU algorithm, and satisfying a technical definition of forgetting does not establish that an erasure request has been fulfilled.

Despite substantial research progress \cite{nguyen2025survey,liu2025threats,liu2025rethinking}, translating MU into an effective means of implementing RTBF remains challenging, particularly in its implementation and evaluation at scale~\cite{oecd2026usercontrol}. Regulatory publications acknowledge the potential of MU while highlighting difficulties in tracing individual data contributions to model parameters, identifying memorized personal information, and assessing the effectiveness of removal methods \cite{cnil2026rights,ico2024rights}. These challenges motivate three questions:

\begin{itemize}
    \item \textbf{Q1: What must be forgotten?}
    How can an organization identify the personal data covered by an erasure request, including relevant duplicates, alternative representations, and records distributed across data sources?

    \item \textbf{Q2: How can forgetting be achieved in practice?}
    To what extent can MU effectively remove the influence of the identified data while meeting operational constraints on processing time, computational cost, and model utility?

    \item \textbf{Q3: How can fulfillment of an erasure request be demonstrated?}
    What evidence can establish the effectiveness of the intervention, communicate its limitations, and support accountability for the outcome?
\end{itemize}

\begin{figure*}
    \centering
    \includegraphics[width=\linewidth]{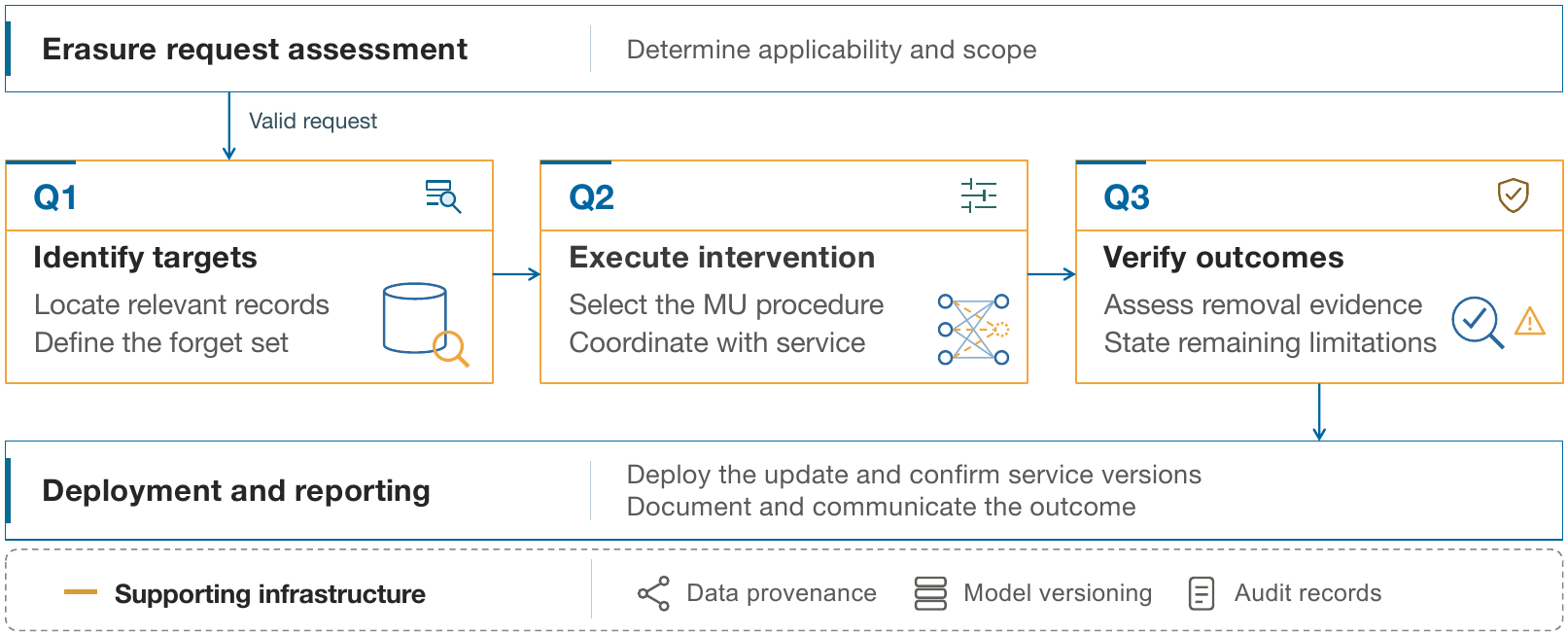}
    \caption{An illustrative workflow for supporting RTBF under GDPR through MU. Q1--Q3 organize the technical analysis within a broader request-handling process. Verification findings may require revisiting target identification or intervention, and deployment checks connect the assessed model to the service actually provided.}
    \label{fig:rtbf_pipeline}
\end{figure*}
Answering these questions requires distinguishing what MU methods demonstrate from what implementing RTBF requires. The practical value of MU depends on how its capabilities support the handling of an erasure request, from identifying the relevant data to updating deployed models and documenting the outcome. Examining this process provides a basis for assessing where MU can support RTBF and where additional technical and organizational measures are needed.

This article critically examines the promise and limits of MU in delivering RTBF under GDPR. Guided by these three questions, we assess technical progress, examine the assumptions underlying claims of successful unlearning, and identify gaps between algorithmic capabilities and practical implementation. We then outline priorities for connecting MU research with accountable data management and the effective exercise of individuals' rights, advancing GDPR's broader objectives of personal data protection.

\section{Understanding RTBF in ML Systems}
\vspace{0.4\baselineskip}

Addressing Q1--Q3 requires establishing how the legal scope of RTBF relates to the technical objectives of MU. This relationship determines what an intervention should address and how its contribution to fulfilling an erasure request should be assessed.

\textbf{Legal scope of RTBF.}
RTBF under GDPR concerns the erasure of personal data when the conditions specified in Article 17 are met. These include situations where data are no longer necessary for their original purpose, consent has been withdrawn without another legal basis for processing, or processing has been unlawful. The right is subject to exceptions, including circumstances involving freedom of expression and information, legal obligations, and certain public-interest purposes~\cite{gdpr2016}. Implementing RTBF therefore begins with determining whether a request establishes an obligation to erase particular personal data. This determination defines the scope of the technical task, including the data and processing activities to be addressed before appropriate measures are selected. MU operates within this process but does not determine whether an individual is entitled to erasure or which exceptions apply.

\textbf{Erasure in datasets and models.}
In ML systems, fulfilling an erasure request may involve both the training dataset and the trained model. Removing a record from the dataset prevents its use in subsequent training, provided that copies and downstream data pipelines are also addressed, but does not automatically change an existing model. Training may encode information about individuals in model parameters, potentially enabling its disclosure or extraction. Nevertheless, a model trained on personal data should not automatically be treated as containing identifiable information about every training participant. Whether the model itself involves personal data requires assessment of the circumstances, including the possibility of identifying individuals or extracting their information~\cite{edpb2024aimodels}. Dataset deletion and model intervention therefore address different parts of the system. Where an erasure obligation extends to personal data retained in a model, deleting the source records alone may leave the relevant processing insufficiently addressed.

\textbf{Technical objectives of MU.}
MU provides a technical means of modifying a trained model to remove the influence of designated training data~\cite{bourtoule2021machine}. A common reference point is the model that would have resulted from training without those data. Exact MU seeks to reproduce the distribution of models obtained through such retraining, under the assumptions of the learning and unlearning procedures~\cite{bourtoule2021machine}. Approximate MU relaxes this objective, using formal bounds or empirical criteria to assess how closely the updated model approaches the reference outcome~\cite{guo20certified}. These approaches offer different trade-offs among computational cost, model utility, and the strength of the evidence supporting removal~\cite{nguyen2025survey}. Their relevance to RTBF lies in the possibility of responding to valid erasure requests without repeatedly rebuilding an entire model. However, their guarantees apply to specified data, procedures, and assumptions and do not independently establish that all information covered by a request has been identified and addressed.

\textbf{Connecting MU with RTBF.}
Similarity to a retrained model, reduced disclosure of personal information, and fulfillment of an erasure request are related but distinct outcomes. Retraining provides a reference for removing designated training records, yet retained data may independently support an inference about the same individual. Conversely, preventing an output through filtering may reduce disclosure without removing the underlying information from the model \cite{cnil2026rights}. Figure~\ref{fig:rtbf_pipeline} places MU within the broader request-handling process. Following assessment of the request's applicability and scope, the workflow connects target identification (Q1), intervention selection and execution (Q2), and outcome verification (Q3), followed by deployment checks and communication of the result. Data provenance, model versioning, and audit records support these activities throughout the process. The following sections examine the capabilities and limitations of MU at each stage, assessing how technical progress contributes to the practical implementation of RTBF.

\section{From Erasure Requests to Unlearning Targets}
\vspace{0.4\baselineskip}

Implementing RTBF requires translating an individual's erasure request into explicit targets for technical intervention. MU methods typically operate on a designated forget set, such as a collection of training samples or the data associated with a particular client \cite{bourtoule2021machine,liu2024survey}. An individual, however, may identify themselves through a name, account, or description of the personal information concerned, without knowing how their data were collected, transformed, or incorporated into training. The organization must therefore connect the request to the relevant records and model components. This translation determines the scope of subsequent unlearning and must be assessed alongside the effectiveness of the algorithm itself.

Consider a customer who submits a valid request to erase personal data held by an AI-powered banking service. Relevant information may appear in original emails, forwarded messages, summaries, and records linked through different account identifiers. Searching for an exact name or email address may identify some records while missing others. Conversely, a broad search may retrieve records about different people with similar identifiers or documents containing information about several individuals. The implementation task is therefore to identify the personal data covered by the request and determine how those data are represented within the training pipeline. Deleting an entire document, removing selected fields, and excluding all records associated with an individual define different intervention scopes, with different consequences for retained information and model utility.

\textbf{Data provenance and traceability.} Existing data management and training designs can support this task. Data provenance records can connect training samples to their sources, while maintained identity mappings can associate records with the individuals concerned. Sample indices and training metadata can then help locate the model components affected by the identified records. For example, partitioned training approaches such as SISA associate data with independently trained model components, allowing updates to focus on the affected partitions~\cite{bourtoule2021machine}. These mechanisms provide a practical foundation for targeted removal when the relevant mappings are available and maintained. Their contribution nevertheless depends on the distinction between locating a known sample within a training architecture and establishing which samples belong within an individual's erasure request.

\textbf{Target identification.} Identifying the appropriate forget set presents distinct challenges in LLMs and FL. In LLMs, personal information may recur across documents, appear under alternative identifiers, or undergo transformations during preprocessing \cite{liu2025rethinking}. Incomplete provenance further complicates tracing these occurrences, so identifying one record does not establish that all relevant records have been located. In FL, the units targeted by unlearning may be individual samples, a user's data, or an entire client's contribution \cite{liu2024survey}, which do not necessarily correspond to the scope of an individual's erasure request. A client may hold data about multiple individuals, while one individual's records may span several clients. Client-level removal may therefore exceed the required scope, whereas removal within a single client may leave relevant contributions elsewhere. Limited central visibility into local datasets further complicates this mapping. In both settings, effective unlearning of a supplied forget set does not establish that the set covers the valid request. Evaluations should therefore distinguish the ability to remove designated data from the ability to identify all data requiring removal.

\textbf{Defining and documenting scope.} Defining the forget set requires distinguishing relevant training records and information memorized from them from inferences independently supported by retained data. The intervention should follow the applicable erasure obligation without assuming that every related output must disappear or unnecessarily removing unrelated information from records concerning multiple individuals. These scope decisions should be documented through the data sources examined, identifiers and matching procedures used, treatment of duplicates and transformed records, and any unresolved uncertainty about coverage. Such documentation helps distinguish failures of target identification from failures of the unlearning procedure and supports evaluation under incomplete mappings or omitted records. Once an erasure request has been translated into explicit unlearning targets, the next question is whether those targets can be effectively addressed under practical deployment constraints.

\section{From Unlearning Targets to Practical Erasure}
\vspace{0.4\baselineskip}

Once the forget set has been identified, the implementation task is to select and execute an intervention that addresses the designated data under practical deployment conditions. Retraining on the remaining dataset provides a reference outcome, but its computational cost can make repeated execution difficult for large models. Exact MU can reduce this cost through training structures that support selective updates, although its efficiency depends on how data and model components are organized \cite{bourtoule2021machine}. Approximate MU offers alternative update procedures, with guarantees or empirical evidence that vary across methods \cite{guo20certified}. These options should be assessed against the intended removal objective, the assumptions supporting their effectiveness, and the resources required for execution. An efficient update with weak evidence of removal and a strong guarantee that cannot be sustained under the expected workload present different implementation limitations. Neither computational efficiency nor theoretical strength alone establishes practical suitability.

\textbf{Model utility and deployment constraints.} Preserving useful model behavior is another consideration. Personal data can contribute to representations and predictions that also support legitimate tasks, making targeted intervention difficult without affecting retained capabilities. This challenge is particularly relevant when removal targets overlap with knowledge or features shared across many records. In LLMs, an intervention may suppress responses to target questions while also reducing performance on related tasks, or leave alternative routes through which the target information remains accessible \cite{liu2025rethinking}. Broad performance degradation should therefore be distinguished from selective removal. In FL, implementation may additionally require coordinating updates across clients and the shared model, subject to constraints on client availability, communication, and access to historical training information \cite{liu2025threats}. These considerations make the suitability of an MU method dependent on the surrounding architecture and workload. A method evaluated under centralized access to training data cannot be assumed to retain the same effectiveness or cost in a distributed deployment.

\textbf{Coordinating unlearning and inference service.} Operational feasibility depends on how unlearning requests interact with ongoing inference service. Executing each request immediately may repeatedly consume resources needed for inference, whereas batching requests can reduce repeated work but prolong the interval before removal. During this interval, continued inference with the existing model requires measures to manage potential exposure. Research has begun to address this challenge by coordinating unlearning execution with inference serving. For example, ERASER combines inference-aware scheduling with an inference consistency certification mechanism~\cite{hu2024eraser}. It identifies queries whose predictions can be certified to remain unchanged after processing pending unlearning requests, allowing those queries to be served before the update is executed. Such mechanisms demonstrate progress in maintaining service while managing the risks of postponed unlearning. Their guarantees nevertheless remain specific to the certified behavior and do not establish that pending data have already been removed or an erasure request fulfilled. Implementing RTBF therefore also requires determining when unlearning is triggered, how long requests remain pending, and how completion is recorded. The relevant processing time spans identification, queueing, execution, validation, and deployment, and must be assessed against the requirement to erase without undue delay~\cite{gdpr2016}. Evaluation should consider the request workload, available resources, interim protections, and deployment time, rather than the duration of an isolated unlearning operation.

\textbf{Deploying and maintaining the update.} Finally, an unlearning operation must lead to an effective deployment change. Producing an updated model does not ensure that all relevant service instances have adopted it. Older model versions, replicas, and associated components need to be identified and managed according to the scope of the request, while later training must avoid reintroducing records designated for erasure \cite{oecd2026usercontrol}. Where personal information is also held in retrieval stores or other system components, those locations require appropriate treatment alongside any model intervention. These are implementation considerations whose significance depends on the system architecture and the applicable obligation. They nevertheless show why the practical outcome cannot be assessed solely at the point when an update procedure terminates. Delivering RTBF requires connecting target identification, model intervention, service coordination, and deployment within a traceable process. Once that process has been executed, the next question is what evidence can demonstrate its effectiveness and support the conclusions communicated to the individual.

\section{From Unlearning Outcomes to Evidence of Erasure}
\vspace{0.4\baselineskip}

Executing an MU procedure produces an updated model, but demonstrating its effectiveness requires evidence connecting the intervention to the intended removal objective. An execution log establishes that a procedure was run, while a change in model behavior establishes that the intervention had an observable effect. Neither observation alone establishes that the designated data have been effectively addressed. Verification must therefore identify the claim being assessed, the evidence supporting it, and the conditions under which that evidence is informative. This distinction is important for RTBF because a statement that an algorithm completed successfully communicates less than a statement explaining which data were addressed, what guarantees apply, and which limitations remain. The scope established during target identification also constrains verification: evidence about a supplied forget set cannot independently establish that the set covers the entire valid request.

\textbf{Formal guarantees and their assumptions.} Formal guarantees provide one foundation for evaluating removal. Exact MU can establish equivalence to the distribution of models obtained through the corresponding retraining procedure \cite{bourtoule2021machine}, while certified approximate approaches can bound a specified difference between the unlearned and retrained outcomes \cite{guo20certified}. Such guarantees offer stronger support for their stated objectives than observations from a limited collection of tests. Their practical significance nevertheless depends on whether the deployed implementation satisfies the assumptions of the analysis. Relevant conditions may concern the learning algorithm, retained training state, randomness, supported deletion operations, and handling of successive requests. A guarantee established for a particular procedure does not automatically extend to modified implementations or deployment settings. Moreover, a mathematical guarantee about model distributions does not itself demonstrate that the correct records were selected or that the resulting model replaced all relevant service instances. Verification must connect the guarantee to the actual data, execution, and deployed artifact.

\textbf{Empirical evidence and its limits.} Empirical evaluation provides complementary evidence, particularly where formal guarantees are unavailable or do not capture the behavior of interest. Common approaches examine performance on the forget set, output probabilities, membership inference, information extraction, and similarity to a retrained reference model \cite{liu2025rethinking}. These measurements address different questions. Reduced accuracy on target examples may indicate disrupted behavior, but it can also reflect broad performance degradation. In LLMs, failure to answer an original question may coexist with successful extraction through paraphrases, additional context, or alternative querying strategies \cite{liu2025rethinking}. Membership inference tests assess whether an attacker can distinguish training participation under a specified setting, rather than whether every item of personal information has been removed. Comparisons with retraining help assess a defined removal objective, but retained data may independently support the same output or inference. Consequently, disagreement with a retrained model and continued disclosure of a target fact require interpretation in relation to the specific claim being tested. Conversely, an unsuccessful attack establishes that the tested strategy did not succeed under the available access and budget, rather than proving that extraction is impossible.

\textbf{Access and independent verification.} The strength of empirical evidence also depends on who conducts the evaluation and what access they possess. A model developer may inspect parameters, training records, and intermediate states, whereas an individual using an API may observe only a restricted set of outputs. An independent auditor may receive additional access, but the conclusions still depend on which model version, records, and procedures can be examined. These differences create a gap between an internally reported result and an externally verifiable claim \cite{thudi2022necessity}. For example, observing that an API no longer returns particular information may provide useful evidence about the service interface without establishing what remains in the underlying model. Likewise, inspecting an updated model does not establish that the same artifact serves production requests. Evaluation should therefore state the access conditions and connect results to identifiable model versions and deployment records. Any additional access granted for verification should also be designed to avoid unnecessary disclosure of the personal data being protected.

\textbf{Documenting evidence for accountability.} For RTBF implementation, accountability requires both taking responsibility for personal data processing and providing traceable evidence of how that responsibility is fulfilled~\cite{oecd2024aiprivacy}. The practical objective is therefore to assemble evidence whose scope matches the conclusion communicated. We propose recording the request and designated targets, the intervention and its applicable guarantees, the evaluation conditions and results, and the model version deployed after processing. The record should identify unresolved uncertainties, including incomplete target coverage or limits on the attacks and interfaces examined. This is a proposed implementation practice rather than a prescribed GDPR certification mechanism. Its value lies in making the reasoning behind a completion claim traceable and open to scrutiny. Verification should also preserve distinctions among claims: evidence that an update was executed, that specified behavior changed, and that a formal removal objective was satisfied should be reported on their own terms. Together, these records can support a reasoned assessment of how the request was handled without presenting a single benchmark score as proof of legal compliance. Connecting technical evidence with documented processing decisions is an essential step toward making MU a dependable component of RTBF implementation.

\section{Research and Implementation Priorities}
\vspace{0.4\baselineskip}

\begin{table*}[!htbp]
\centering
\caption{Promises, implementation gaps, and priorities for using MU to support RTBF under GDPR.}
\label{tab:rtbf_mu_summary}
\small
\renewcommand{\arraystretch}{1.2}
\begin{tabular}{@{}p{0.15\textwidth} p{0.23\textwidth} p{0.28\textwidth} p{0.23\textwidth}@{}}
\hline
\textbf{Dimension} &
\textbf{What MU can offer} &
\textbf{Remaining implementation gap} &
\textbf{Priority} \\
\hline

\textbf{Target identification (Q1)} &
Targeted updates once samples, users, or clients have been designated. &
The forget set may omit relevant records or include data outside the valid request's scope. &
Maintain provenance and identity mappings, and evaluate request-level coverage. \\
\hline

\textbf{Effective removal (Q2)} &
Exact or approximate procedures for removing designated training data's influence. &
Guarantees depend on specific assumptions, and interventions may impair retained capabilities. &
Check applicable assumptions and assess removal effectiveness alongside retained utility. \\
\hline

\textbf{Operational execution (Q2)} &
Selective updates, batching, and scheduling to reduce costs and service disruption. &
Successive requests introduce waiting periods, resource contention, and deployment coordination. &
Evaluate total processing time, interim protections, service costs, and deployment completion. \\
\hline

\textbf{Outcome verification (Q3)} &
Formal guarantees and empirical tests supporting defined removal claims. &
Finite tests and restricted access limit conclusions about residual information and deployed behavior. &
Combine complementary evidence, report evaluation conditions, and support independent examination. \\
\hline

\textbf{Accountability (Q3)} &
Technical evidence about an intervention and its guaranteed or measured effects. &
Results must be connected to the request's scope and the model versions actually serving users. &
Maintain traceable records linking scope, execution, evaluation, and deployment. \\
\hline
\end{tabular}
\end{table*}

The analysis of Q1--Q3 in previous sections shows that the practical contribution of MU depends on the connections between identifying relevant data, executing an intervention, and demonstrating its outcome. A removal guarantee applies to designated targets, operational improvements determine how an intervention reaches deployment, and verification establishes which conclusions the available evidence supports. Table~\ref{tab:rtbf_mu_summary} brings these findings together, highlighting both the capabilities MU offers and the implementation gaps that remain. Building on this assessment, we identify three priorities for connecting technical progress with the effective exercise of RTBF under GDPR.

\textbf{Evaluating request-level coverage.}
The target-identification gaps in Q1 call for evaluations that begin with an individual's request and examine how it is translated into a forget set. Controlled tasks can represent the same individual through multiple identifiers, distribute relevant records across sources or clients, and include duplicates, transformed records, and documents concerning several people. Researchers can then measure missed records and incorrectly selected material separately from failures of the unlearning procedure. Comparing outcomes under complete identification with those obtained under realistic identification errors would reveal how coverage affects the final result. Provenance records and identity mappings should also be assessed for their accuracy, maintenance costs, and additional personal data requirements. This would establish when particular identification practices support reliable targeting and where uncertainty about coverage remains.

\textbf{Designing for continuous erasure requests.}
The execution challenges in Q2 require evaluation under workloads that combine successive erasure requests with ongoing inference. Relevant measurements include the time from request receipt to deployment of the updated model, computational and communication costs, inference latency, removal effectiveness, and retained utility. Reporting these measurements together would reveal whether an efficiency gain depends on longer waiting periods, additional hardware, or reduced service quality. Evaluation should also examine whether removal guarantees and model behavior remain reliable across repeated or overlapping requests. System designs should specify when pending requests trigger execution, how exposure is managed during the waiting period, and how updated models replace relevant service instances. Subsequent training should be included in this assessment to examine whether designated records can re-enter the pipeline. These evaluations would clarify when batching, selective updates, and inference-aware scheduling provide sustainable benefits throughout the request-handling process.

\textbf{Making erasure claims auditable.}
The verification gaps in Q3 call for a clear connection between each completion claim and its supporting evidence. Formal guarantees should state their assumptions and explain how the implementation satisfies them. Empirical results should identify the evaluated targets, reference models, attack strategies, access conditions, query budgets, and uncertainty in the findings. A structured evidence record can link these results to the request, intervention, and deployed model version, enabling reviewers to examine how the reported conclusion was reached. Independent examination requires access appropriate to the claim, with safeguards against unnecessary disclosure of protected data. Where access is restricted, the resulting limits on verification should be explicit. Shared reporting practices would improve comparison across methods and deployments while preserving the distinction between technical evidence and a determination of GDPR compliance.

Together, these priorities provide a basis for translating the legally determined scope of an erasure request into technical acceptance criteria. Technical teams, data protection professionals, and auditors can jointly establish which records and processing activities are covered, what removal objective is appropriate, and what evidence would support the reported outcome. Such criteria should distinguish information attributable to designated records from inferences independently supported by retained data, and account for the assumptions underlying each guarantee or test. This collaboration would make implementation decisions easier to justify and scrutinize, while preserving the role of contextual legal assessment. The resulting measure of progress is how reliably MU enables organizations to act on valid requests and explain the outcome, strengthening its contribution to RTBF and GDPR's broader objectives of personal data protection.

\section{Conclusion}

Delivering RTBF under GDPR requires connecting MU capabilities with three practical requirements: identifying what must be forgotten, executing effective interventions under operational constraints, and providing credible evidence of the outcome. Strong removal guarantees cannot compensate for incomplete target identification or deployment. Future progress requires evaluating complete request workflows, supporting continuous unlearning demands, and making erasure claims auditable. Integrating these advances with accountable data management can strengthen MU's contribution to RTBF and GDPR's broader objectives of protecting personal data and individuals' control over their use.

\vspace*{-8pt}

\section{ACKNOWLEDGMENTS}
This research is supported by the National Research Foundation, Singapore and Infocomm Media Development Authority under its Trust Tech Funding Initiative. Any opinions, findings and conclusions or recommendations expressed in this material are those of the author(s) and do not reflect the views of National Research Foundation, Singapore and Infocomm Media Development Authority.

\def\refname{REFERENCES}

\bibliographystyle{IEEEtran}
\bibliography{mybibliography}

\begin{IEEEbiography}{Ziyao Liu}{\,}received a Ph.D. degree in computer science from Nanyang Technological University, Singapore, in 2023. He is currently a research fellow with the National Centre for Research in Digital Trust (DTC), Singapore. His research interests include AI safety and privacy-enhancing technologies.
% \vadjust{\vfill\pagebreak}
\end{IEEEbiography}

\begin{IEEEbiography}{Yu Jiang} {\,} is currently pursuing a Ph.D. degree in College of Computing and Data Science from Nanyang Technological University, Singapore.
She received a M.Phil. degree in Computer and Information Engineering from The Chinese University of Hong Kong, Shenzhen, China, in 2022, and a bachelor's degree from Xiamen University, China, in 2020. Her research interests include trustworthy AI and distributed systems.
\end{IEEEbiography}

\begin{IEEEbiography}{Kwok-Yan Lam}{\,} received the BSc degree (1st Class Hons.) from the University of London in 1987, and the PhD degree from the University of Cambridge in 1990. He was a visiting scientist with the Isaac Newton Institute, Cambridge University, and a visiting professor with the European Institute for Systems Security. He is currently the associate vice president (Strategy and Partnerships) in the president’s Office and professor in the College of Computing and Data Science at Nanyang Technological University, Singapore. He is also the executive director of the Digital Trust Centre Singapore (DTC), executive director of the Singapore AI Safety Institute, and director of the Strategic Centre for Research in Privacy-Preserving Technologies and Systems (SCRiPTS). He has been a professor of Tsinghua University, PR China (2002–2010) and a faculty member of the National University of Singapore and the University of London since 1990. From 2020, has been on part-time secondment to the INTERPOL as a Consultant at Cyber and New Technology Innovation. Professor Lam has been a board member of International Telecommunication Union (ITU)’s Academic Advisory Body on Emerging Technologies since September 2025. He also serves as a member of the OECD Privacy Enhancing Technologies (PETs) Policy Advisory Board of the Organisation for Economic Co-operation and Development (OECD) from October 2026. His research interests include distributed systems, intelligent systems, IoT security, distributed protocols for blockchain, homeland security, cybersecurity, and AI safety. In 1998, he was the recipient of the Singapore Foundation Award from the Japanese Chamber of Commerce and Industry in recognition of his research and development achievement in information security in Singapore and the 2022 Singapore Cybersecurity Hall of Fame Award. In 2026, he received the National Day Award – Public Administration Medal (Silver), Singapore Prime Minister’s Office.
% \vspace*{8pt}
\end{IEEEbiography}

\end{document}